\documentclass[aps,prl,preprint,titlepage,superscriptaddress,nofootinbib]{revtex4-2}
\usepackage{microtype,csquotes}

\usepackage{amsmath,amssymb}
\usepackage{graphicx}
\usepackage{booktabs}
\usepackage[colorlinks=true,allcolors=blue,pdfusetitle]{hyperref}
\hypersetup{%
    pdfsubject={Monopoles and Hypercharge and Gravity}
    pdfkeywords={hypercharge, chiral anomaly, monopole}
}
\usepackage{cleveref}
\usepackage{orcidlink}

\newcommand{\Z}{\mathbb{Z}}
\newcommand{\R}{\mathcal{R}}
\newcommand{\Vol}{\operatorname{Vol}}

\usepackage{amsthm}
\newtheorem{lemma}{Lemma}
\newtheorem{theorem}{Theorem}
\crefname{lemma}{Lemma}{Lemmas}
\crefname{theorem}{Theorem}{Theorems}
\crefname{section}{Sec.}{Secs.}

\begin{document}

\title{Monopole cores single out the Standard Model hypercharge}

\author{Triparno Bandyopadhyay\,\orcidlink{0000-0002-6744-8972}}
\affiliation{Nayanta University, Paud Road, Pune, India}

\begin{abstract}
    A consistent quantum field theory must cancel its chiral gauge
    anomalies. For the Standard Model to hold at all scales, its
    fermions must cancel them, yet with three generations and gauge
    group \(SU(3)\times SU(2)\times U(1)/\Z_6\) infinitely many
    hypercharges do. If the gauge group is faithful and all allowed
    magnetic charges exist, monopoles single out the observed one: we
    prove its minimal monopole alone binds the fewest chiral modes, and
    only its idealised core has a four-fermion boundary with no more
    entropy than one Callan--Rubakov core per generation.
\end{abstract}

\maketitle

\emph{Introduction:} A consistent quantum field theory must cancel its
chiral gauge anomalies. An effective theory can carry an anomalous
spectrum, but only with massive gauge fields and a maximal cutoff,
beyond which it breaks down~\cite{Preskill:1991}. For the Standard Model
to hold beyond any such scale, the anomalies must cancel among its own
fermions. This is a condition on the structure of the theory itself, and
it does not fix the hypercharges. For one generation, cancellation of
the gauge and mixed gravitational anomalies leaves two assignments up to
relabelling~\cite{Geng:1989,Minahan:1990,Lohitsiri:2019}: the observed
hypercharge, and the assignment of Minahan, Ramond and Warner
(MRW)~\cite{Minahan:1990}. With three generations and charges that may
differ between generations, the anomaly-free assignments form an
infinite family~\cite{Allanach:2018}. They are usually narrowed with
outside input: a Higgs doublet with Yukawa couplings, the observed
electric charges, or
unification~\cite{Georgi:1980pd,Foot:1990uf,Rudaz:1990vb,Sladkowski:1991gf}.
Anomaly cancellation also guarantees that every monopole of a consistent
theory admits a symmetric boundary condition for the fermions at its
core, since the two-dimensional anomalies there are the four-dimensional
ones contracted with the flux~\cite{BoyleSmith:2019,vanBeest:2025}. We
ask how simple that boundary can be.

The observed charges obey a congruence that ties them to the centre of
\(SU(3)\times SU(2)\), \(6Y\equiv3n_2-2n_3\pmod6\) for a field of
triality \(n_3\) and \(SU(2)\) centre charge \(n_2\). It allows the
gauge group to be the quotient \(SU(3)\times SU(2)\times U(1)/\Z_6\),
and it has been studied as the origin of charge
quantisation~\cite{Hucks:1991,Hattori:2010,Hashimoto:2013,Tong:2017,Davighi:2019}.
Of the two one-generation hypercharges only the observed one obeys it.
With three generations the assignments obeying it, \(6Y+6W\) with \(W\)
integral, form an infinite family~\cite{SM}.

We show that the physics of monopoles singles out the observed
hypercharge within that family. If the gauge group acts
faithfully~\cite{Banks:2010,Harlow:2018} and every allowed magnetic
charge is realised~\cite{Polchinski:2003}, as expected in quantum
gravity, the minimal stable monopole of the faithful group
exists~\cite{Tong:2017,BrandtNeri:1979}. At its core the fermions reduce
to two-dimensional chiral modes, which need a symmetric boundary
condition~\cite{BoyleSmith:2019}; we characterise it by the dimension
\(\Delta\) of the lowest bulk operators whose one-point functions
generate it, and by its boundary entropy \(\ln g\). Among the
anomaly-free three-generation assignments locked to the centre, we prove
analytically that the observed hypercharge is, up to relabelling, the
unique one whose minimal monopole binds the fewest chiral modes, and the
unique one whose core admits a boundary generated by four-fermion
operators (\(\Delta=2\)) with \(g^2\leq8\), one Callan--Rubakov
core~\cite{Rubakov:1981,Callan:1982} per generation; every other has
\(\Delta\geq3\) or \(g^2\geq16\), at every monopole with nonzero abelian
flux.

\emph{Premises:} We use four, and for three generations, a fifth.
    (i)~\emph{Matter}: one or three generations of left-handed Weyl
    fermions in the Standard Model representations of \(SU(3)\times
    SU(2)\), with a single abelian factor whose charges \(X\) are
    primitive integers, constrained only by the perturbative anomaly
    conditions, global anomalies adding nothing~\cite{Davighi:2019}. 
    (ii)~\emph{Gravity}: the gauge group acts faithfully on these
    fermions, which we take to be all the matter that fixes its global
    form, and every magnetic charge allowed by Dirac quantisation in the
    faithful group is
    realised~\cite{Banks:2010,Harlow:2018,Polchinski:2003}; what is
    conserved is the class in the fundamental group, \(\Z\).
    (iii)~\emph{Core}: the fermions at the monopole are treated in the
    lowest partial wave, and the core imposes a conformal boundary
    condition of the form given by Boyle Smith and Tong, a rational
    orthogonal gluing of in-movers to out-movers, that preserves every
    abelian charge unbroken there, the Cartan
    generators~\cite{BoyleSmith:2019,Brennan:2023,Khoze:2024}. Some
    boundaries preserving non-abelian symmetries, such as those of
    Ref.~\cite{Ohmori:2026}, which are not rational orthogonal gluings,
    lie outside this class. The observed core below also preserves the
    \(SU(2)\) inside colour that the minimal monopole leaves unbroken.
    Its modes are rotation singlets, while requiring these
    symmetries could only remove boundaries, so no exclusion is
    affected~\cite{SM}. The core lies far inside \(1/m_W\) and
    \(1/\Lambda_{\rm QCD}\), where the gauge group is unbroken; beyond
    leading order, gauge-field fluctuations lift some of the
    modes~\cite{vanBeest:2025}. So our results classify boundary
    conditions in this idealised description. Anomaly matching protects
    the anomalies of the core under these corrections, but not its mode
    content, so \(N\), \(\Delta\) and \(g\) are leading-order
    statements.
    (iv)~\emph{Ranking}: where a selection by the boundary measures is
    claimed, cores are ranked by \(\Delta\), a measure we define below,
    and then by \(g\), including between theories with different movers.
    (v)~\emph{Global form}: the gauge group is \(SU(3)\times SU(2)\times
    U(1)/\Z_6\). This is the form to which the observed charge
    quantisation points~\cite{Alonso:2024pmq,Koren:2024}, but it fixes
    the charges only modulo six. No Higgs field, Yukawa coupling or
    particular charge assignment is used. 
    The count of modes uses (i), (ii), (v) and the lowest partial wave
    of (iii); the boundary result uses all of (iii), and reading it as a
    selection adds (iv).

\emph{One Generation:} Take left-handed Weyl fermions \(Q\sim(\mathbf
3,\mathbf 2)\), \(u^c, d^c\sim(\bar{\mathbf 3},\mathbf 1)\),
\(L\sim(\mathbf 1,\mathbf 2)\), \(e^c\sim(\mathbf 1,\mathbf 1)\), with
abelian charges \((q,u,d,l,e)\). The \(SU(3)^2U(1)\),
\(SU(2)^2U(1)\)~\cite{Adler:1969,Bell:1969,Bouchiat:1972,Gross:1972,Georgi:1972}
and mixed gravitational
conditions~\cite{Delbourgo:1972,AlvarezGaume:1984} give \(u+d=-2q\),
\(l=-3q\) and \(e=6q\). The cubic condition then reduces to
\begin{align}
    \label{eq:factor}
    q\,(ud+8q^2)=0.
\end{align}
For \(q\neq0\), \(\{u,d\}=\{-4q,2q\}\). This is the observed
hypercharge, \(6Y=(1,-4,2,-3,6)\), up to the relabelling
\(u^c\leftrightarrow d^c\). For \(q=0\), the solution is
\(X_{\text{MRW}}=(0,1,-1,0,0)\). Primitivity fixes the normalisation in
each branch, so these are the only two.

Here, we recall the locking
condition~\cite{Hucks:1991,Hattori:2010,Hashimoto:2013,Tong:2017,Davighi:2019}.
Let \(\omega=e^{2\pi i/3}\). An element \(z=(\omega^a,(-1)^b,e^{2\pi
i\theta})\) of the centre of \(SU(3)\times SU(2)\) times the abelian
factor, \(a\in\Z_3\), \(b\in\Z_2\) and \(\theta\in\mathbb
R/\Z\), acts on a field of triality \(n_3\), \(SU(2)\) centre charge
\(n_2\) and charge \(x\) by the phase \(\omega^{an_3}(-1)^{bn_2}e^{2\pi
i\theta x}\).

For the observed hypercharge, every fermion obeys
\begin{align}
    \label{eq:z6}
    6Y\equiv 3n_2-2n_3 \pmod 6,
\end{align}
so with \(X=6Y\) the phase \(e^{2\pi iX/6}\) equals
\((-1)^{n_2}\omega^{-n_3}\). The element \(z_6=(\omega,-1,e^{2\pi
i/6})\), that is \(a=b=1\) and \(\theta=\tfrac16\), therefore acts
trivially on all the matter and generates a \(\Z_6\).

For MRW, triviality on \(L\) forces \(b=0\), and on \(u^c\) and \(d^c\),
of equal triality and charges \(\pm1\), it requires
\(\omega^{-a}e^{\pm2\pi i\theta}=1\). So \(a=0\) and \(e^{2\pi
i\theta}=1\): no nontrivial element acts trivially. The observed
hypercharge is locked to both centres, and MRW to neither.

 The gauge group must act faithfully: otherwise Wilson lines charged
 under the kernel of its action on the matter could not be screened,
 leaving an exact electric one-form symmetry, which quantum gravity is
 expected to forbid~\cite{Banks:2010,Harlow:2018,Reece:2023}. The
 faithful gauge group is therefore \(SU(3)\times SU(2)\times U(1)/\Z_6\)
 for the observed hypercharge and the unquotiented product for MRW\@. Its
 magnetic charges are those allowed by Dirac
 quantisation~\cite{Dirac:1931,GNO:1977} with respect to every field. In
 the Cartan torus, with fluxes \(\mathbf m=(m_X,m_L,m_c,m_8)\) along the
 abelian generator, \(2T^3\) of \(SU(2)\), and \(2T^3\) and
 \(2\sqrt3\,T^8\) of \(SU(3)\), this means \(q_i(\mathbf m)=\sum_a m_a
 t_{a,i}\in\Z\) for every fermion and gauge boson. The minimal monopoles
 are those of smallest abelian flux that are stable in the sense of
 Brandt and Neri~\cite{BrandtNeri:1979}: every \(W\) boson and gluon has
 effective charge \(|q|\leq1\). They are
\begin{align}
    \label{eq:monopoles}
    \mathbf m_Y=\left(\tfrac16,\tfrac12,0,\tfrac13\right),\qquad \mathbf m_{\text{MRW}}=(1,0,0,0),
\end{align}
each up to the Weyl group. For the observed hypercharge these are all
the stable sectors with flux \(\tfrac16\)~\cite{SM}. The first carries
one sixth of the minimal flux of the unquotiented group, in units where
\(X=6Y\) has integer charges, its centre fluxes making the Dirac string
invisible; the second carries a whole unit. By completeness both exist.
Minimal refers to flux and stability, not mass; the other sectors are
treated below.

In the lowest partial wave, component
\(i\) gives \(|q_i|\) chiral fermions on the half-line, moving in or out
according to the sign of \(q_i\). At \(\mathbf m_Y\) there are four
in-movers (two colours of the upper \(Q\), one \(d^c\), the \(e^c\)) and
four out-movers (one colour of the lower \(Q\), two \(u^c\), the lower
\(L\)). At \(\mathbf m_{\text{MRW}}\) the three colours of \(u^c\) move
in and those of \(d^c\) move out. A boundary condition preserving all
the abelian charges is a rational orthogonal \(\R\) with \(\bar Q\R=Q\),
where \(Q\) and \(\bar Q\) are the in- and out-mover charges. Its
boundary state is a sum over
\(\Lambda[\R]=\{\lambda\in\Z^N:\R\lambda\in\Z^N\}\), with
Affleck--Ludwig boundary \(g\)-factor \(g=\sqrt{\Vol\Lambda[\R]}\) and
boundary entropy \(\ln g\)~\cite{BoyleSmith:2019,Affleck:1991}. The
boundary state gives nonzero one-point functions exactly to the bulk
operators
\(V_\lambda=e^{i(\lambda\cdot\phi_{\text{in}}-\R\lambda\cdot\phi_{\text{out}})}\)
with \(\lambda\in\Lambda[\R]\), with \(\langle V_\lambda\rangle\propto
r^{-|\lambda|^2}\) at distance \(r\)~\cite{Cardy:1991}, where
\(|\lambda|^2\) is their dimension in the two-dimensional theory of the
movers. These are one-point functions induced by the boundary condition,
not dynamically generated condensates. A basis of \(\Lambda[\R]\)
generates all of them, and the corresponding cosines form a symmetric
gapping set~\cite{Wang:2013}. Let \(\Delta\), the generating dimension,
be the smallest possible largest \(|\lambda|^2\) over bases: the
dimension of the operators needed to generate the boundary. We use
\(\Delta\) and \(g\), properties of the boundary condition itself, as
two measures of the complexity of the core.

Both have a meaning. A vector \(\lambda\in\Lambda[\R]\) is an
integer in-state, a local composite, that the core scatters into the
integer out-state \(\R\lambda\); a single fermion scatters into a
twisted sector~\cite{vanBeest:2023,Tong:2026,Wei:2026,Cordova:2026}. An
integer vector of norm \(|\lambda|^2\leq3\) is a sum of that many signed
unit vectors, so \(\Delta=2\) means that the scattering processes of the
core are generated by single reflections and four-fermion processes, in
which two in-going excitations, particles or holes, scatter into two
out-going ones, while \(\Delta=3\) means that some three-to-three
process is irreducible. Where we read the results as a selection, we
rank by \(\Delta\) first and by \(g\) among equals. This ordering is an
assumption, with a heuristic behind it: \(\Delta\) counts the fermions
that the elementary processes of the core must involve, while \(g\)
measures its size at fixed \(\Delta\). For one generation the two
measures agree (\cref{eq:result}).

For one generation, at both monopoles, the preserved charges have rank
\(N\) on the \(N\) in-movers, so \(\bar Q\R=Q\) fixes \(\R\): it is the
\(N\)-flavour dyon boundary \(\R=\mathbb{I}-\tfrac2N J\), with \(J\) the
all-ones matrix, and \(g^2\) is \(N/2\) for even \(N\) and \(N\) for odd
\(N\). For the observed hypercharge \(N=4\) and
\(\Lambda[\R]=D_4=\{\lambda:\sum\lambda_i\text{ even}\}\), of index
\(2\) in \(\Z^4\). This is the Callan--Rubakov
boundary~\cite{Callan:1982,Rubakov:1981}, whose outgoing states carry
half-integer charges, as found for the Standard Model in
Ref.~\cite{vanBeest:2023}; a detector sees each as a hard particle with
a soft cloud of pairs~\cite{Kitano:2021pwt,Hamada:2022,Tong:2026}. Its
lattice is spanned by vectors of norm two. For MRW, \(N=3\) and its
lattice \(\{\lambda:\sum\lambda_i\equiv0\bmod3\}\), of index \(3\),
needs a vector of norm three:
\begin{align}
    \label{eq:result}
    g_Y=\sqrt2,\ \ \Delta_Y=2,\qquad g_{\text{MRW}}=\sqrt3,\ \ \Delta_{\text{MRW}}=3.
\end{align}
The MRW core needs the three-to-three process of the three colours of
\(u^c\), which no two-to-two process generates. Adding colour flux
\((m_c,m_8)=(\tfrac12,\tfrac12)\) to the MRW monopole gives a gluon
\(|q|=2\), so that sector is unstable.

\Cref{tab:quotients} recomputes the minimal monopole of the observed
hypercharge for each global form \(SU(3)\times SU(2)\times
U(1)/\Gamma\), the unfaithful ones as counterfactuals: only with both
centres locked does it win, so the contrast in \cref{eq:result} is
carried by the locking.

\begin{table}[t]
\begin{tabular}{lcccc}
\toprule
\(\Gamma\) & flux & movers & \(g_Y^2\) & \(g_{\text{MRW}}^2\) \\
\midrule
\(\Z_6\) (faithful) & \(1/6\) & \(4\) & \(2\) & \(3\) \\
\(\Z_3\) & \(1/3\) & \(6\) & \(3\) & \(3\) \\
\(\Z_2\) & \(1/2\) & \(9\) & \(6\) & \(3\) \\
\(1\) & \(1\) & \(18\) & \(\geq4\) & \(3\) \\
\bottomrule
\end{tabular}
\caption{The minimal stable monopole of the observed hypercharge for
each global form, minimised over all boundaries preserving the charges,
against the MRW monopole. Only \(\Z_6\) is the faithful form; the other
rows are counterfactual. MRW is locked to neither centre, so its only
consistent global form is the product group and its entry is the same in
every row. A bound \(g^2\geq4\) means that an exhaustive search over
denominators up to three finds no boundary~\cite{SM}.}
\label{tab:quotients}
\end{table}

\emph{Three Generations:} With three generations the charges of the
three copies of each species may differ. A primitive assignment is
locked to \(\Z_6\) exactly when it agrees with \(6Y\) modulo \(6\) on
every field (after fixing the overall sign of \(X\)), \(X=6Y+6W\) with
\(W\) integral, and the anomaly conditions become conditions on
\(W\)~\cite{SM}. By premise~(v) these are the assignments allowed. We
count assignments up to the relabellings that leave the theory unchanged
when \(X\) is the only abelian factor: permutations of the copies of
\(Q\), of \(L\) and of \(e^c\), and of all six copies of \(u^c\) and
\(d^c\). With \(|W_i|\leq2\) there are \(258\) locked classes, including
\(6Y\). Each is compared at its minimal \(\Z_6\) monopoles, the Weyl
images of \(\mathbf m_Y\), which have the same movers up to relabelling.

The observed hypercharge binds \(N=12\) in-movers there. The smallest squared
boundary \(g\)-factor over all its boundaries is \(g^2=6\), reached by a
boundary mixing the generations, but it is shared by the class
\(F_3=6Y+6(L_3+e^c_3-L_1-e^c_1)\), up to relabelling the generations, a
member of the family \(F_v\) below. The generating dimension separates
them. A boundary with \(\Delta\leq2\) has \(\Lambda[\R]\) spanned by
integer vectors of norm one and two, \(\pm e_i\) and \(\pm e_i\pm e_j\).
Such a lattice splits over the in-movers: those \(i\) with
\(e_i\in\Lambda[\R]\) form a set \(S\), and the rest fall into blocks
\(B\), the sets of in-movers linked by some \(\pm e_i\pm e_j\). On each
block \(\Lambda[\R]\) has full rank, which the vectors \(e_i-e_j\) alone
do not give. Therefore, it also contains some \(e_i+e_j\), hence \(2e_i\), and
it is \(D_B=\{\lambda\in\Z^B:\sum_{i\in B}\lambda_i\text{ even}\}\).
Thus
\begin{align}
    \label{eq:roottype}
    \Lambda[\R]=\Z^S\oplus\textstyle\bigoplus_B D_B,
\end{align}
proved as Lemma~1 of the Supplemental Material~\cite{SM}. An in-mover in
\(S\) is reflected on its own, into a single out-mover of opposite
charges. A block is glued as a whole, like the one-generation core,
whose lattice is \(D_4\). Each summand contains twice its integer
lattice, so \(2\Z^N\subseteq\Lambda[\R]\) and \(2\R\) is integral. This
reduces the question to boundaries of denominator two, which an exact
enumeration settles. Moreover, the rows and columns of \(2\R\) have norm
\(4\), which forces every block to have exactly four coordinates, on
which \(\R\) acts as a \(4\times4\) matrix with entries \(\pm\tfrac12\):
every block is a copy of the Callan--Rubakov core, and
\(g^2=2^{\#\text{blocks}}\). So \(|S|\leq z\), with \(z\) the largest
number of disjoint pairs of an in-mover and an out-mover with opposite
charges. The remaining \(N-|S|\geq N-z\) in-movers need at least
\((N-z)/4\) blocks:
\begin{align}
    \label{eq:bound}
    g^2\geq2^{\lceil(N-z)/4\rceil}\quad\text{whenever }\Delta\leq2.
\end{align}
For the observed hypercharge the bound gives \(8\) as the smallest
\(g^2\) among boundaries with \(\Delta\leq2\), attained by three
Callan--Rubakov cores, one per generation. The class tied with it on
\(g\) has no boundary of denominator two at all: the out-movers of its
doublet with \(X=-9\) carry charges that are neither minus those of an
in-mover nor half a signed sum of four, so \(\Delta\geq3\)~\cite{SM}.

Ranking \(g\) first is not favoured by the dynamics either: the
\(g\)-theorem~\cite{Affleck:1991,Friedan:2004} orders boundary flows
within one theory, not between theories, and no relevant symmetric
operator leaves the \(\Delta=2\) core of \(6Y\), nor the \(g^2=6\)
boundaries of \(6Y\) and \(F_3\)~\cite{Callan:1994,Recknagel:1998,SM}.

The bound \cref{eq:bound} settles every \(W\). At the \(\Z_6\) monopole
each field binds movers in proportion to its charge: \(|x_Q|\) for
\(Q\), plus \(2\) when \(x_Q=1\); \(|x|/2\) for each of the six
antitriplets, \(u^c\) and \(d^c\) alike, whose charges we write
\(x_{\bar{\mathbf 3}}\), since the relabellings mix them; \(|x_L|/3\)
and \(|x_e|/6\) for the leptons. In- and out-movers are equally many in
total, so \(N-z\) is half the number left unpaired. Quark movers never
pair. Opposite-charge pairs form only between lepton doublets and
between charged-lepton singlets, and the in-movers left unpaired there
number at least \(|\sum x_L|/6+|\sum x_e|/12\). With \(\sigma=\sum
x_Q\), the \(SU(3)^2U(1)\), \(SU(2)^2U(1)\) and gravitational conditions
give \(\sum x_{\bar{\mathbf 3}}=-2\sigma\), \(\sum x_L=-3\sigma\) and
\(\sum x_e=6\sigma\), so
\begin{align}
    \label{eq:Nz}
    N-z\geq\tfrac12\textstyle\sum|x_Q|+n_1+\tfrac14\sum|x_{\bar{\mathbf 3}}|+|\sigma|\geq12,
\end{align}
with \(n_1\) the number of \(x_Q=1\). Since every \(x_Q\equiv1\pmod6\),
\(\sigma\equiv3\pmod6\); for \(|\sigma|\geq9\) the middle expression is
at least \(18\), and for \(\sigma=\pm3\) it is minimised over the
finitely many quark charges with that sum. Equality requires
\(\sigma=\pm3\) with the quark charges fixed, and the cubic condition
then leaves \(6Y\) and two families, \(F_v\) and \(G_v\), labelled by
\(v\equiv3\pmod6\): \(F_v\) has the quarks of \(6Y\), \(x_L=(-9,v,-v)\)
and \(x_e=(0,6,12)\); \(G_v\) has \(x_Q=(1,1,-5)\), antitriplets
\((-4,2,2,2,2,2)\), \(x_L=(9,v,-v)\) and \(x_e=(-6,-6,-6)\). In both the
doublets of charge \(\pm v\) pair completely and the remaining movers do
not depend on \(v\). A core with \(g^2=8\) would need the remaining
movers to form three blocks of four in- and four out-movers, each
anomaly-free on its own since \(\R\) is orthogonal on it; for \(F_v\)
the in-movers with \(x=12\), and for \(G_v\) those with \(x=9\), cannot
be so placed~\cite{SM}. Hence: \emph{At the minimal monopoles of a
    \(\Z_6\)-locked three-generation assignment no boundary has
    \(\Delta=1\). For every \(W\), the observed hypercharge is, up to
    relabelling, the unique such assignment with a boundary of
\(\Delta=2\) and \(g^2\leq8\); for every other, each boundary has
\(\Delta\geq3\) or \(g^2\geq16\)}~\cite{SM}. Since no boundary has
\(\Delta=1\), this is the minimum with \(\Delta\) ranked first; read as
a selection, it uses premise~(iv). The other monopoles that completeness
requires do not change it: at every other sector with nonzero abelian
flux, quark movers never pair, and their number with the anomaly
conditions gives \(N-z\geq13\) for every \(W\), so \(g^2\geq16\) for any
boundary with \(\Delta\leq2\) there~\cite{SM}. Sectors with zero abelian
flux are in the trivial class, unstable except the vacuum, and not
required by completeness; they must be excluded, since at the coroot
\(m_L=1\) \(111\) of the \(258\) classes reach \(\Delta=2\),
\(g^2=8\)~\cite{SM}.

\Cref{eq:Nz} also answers a simpler question. The number \(N\) of
in-movers is the central charge of the two-dimensional theory at the
core. By the counts above it is a weighted size of the charges,
\(N=\tfrac1{12}\sum d|x|+n_1\), with \(d\) the dimension of the
multiplet. The observed hypercharge is the unique locked class whose
minimal monopole binds the fewest modes, \(N=12\), for every \(W\) and
with no ranking. Indeed \(N\geq N-z\geq12\), and \(N-z=12\) only for
\(6Y\), \(F_v\) and \(G_v\); but in \(F_v\) and \(G_v\) the doublets of
charge \(\pm v\) always pair, so \(z\geq1\) and \(N\geq13\), as for
\(F_3\). Every other sector with nonzero abelian flux has \(N\geq
N-z\geq13\), so over the whole spectrum of such sectors \(6Y\) is the
only locked class with a core of \(12\) modes, or with a \(\Delta=2\)
core of \(g^2\leq8\); sectors with zero abelian flux, excluded above,
would give every class \(N=12\) at the coroot \(m_L=1\). Every pair
counted by \(z\) is a gauge-invariant mass term, \(L_iL_j\) or
\(e^c_ie^c_j\) with opposite charges, and \(F_v\) and \(G_v\), \(F_3\)
among them, all have one. For matter without mass terms \(z=0\), and
\cref{eq:bound} with \(N\geq12\) gives the boundary result at once; the
block condition is what excludes the vector-like competitors when they
are allowed. The count and the \(\Delta\)-first ranking select the same
class, each without the other. Across global forms counting fails, while
\(\Delta\) first and then \(g\) selects the observed hypercharge in both
regimes; we make no claim for a ranking by \(g\) first~\cite{SM}.

\begin{figure}[t]
\includegraphics{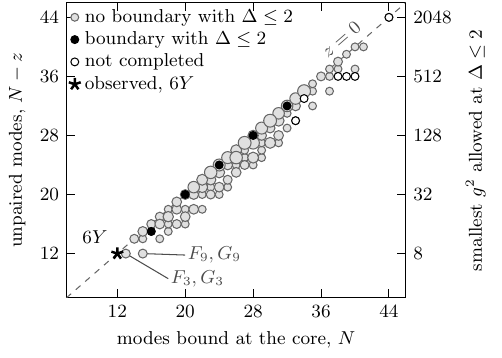}
\caption{The \(258\) \(\Z_6\)-locked three-generation assignments
    \(X=6Y+6W\) with \(|W_i|\leq2\), each at its minimal monopole,
    placed by the number \(N\) of chiral modes bound at the core and the
    number \(N-z\) left without a partner of opposite charge; the dashed
    line is \(z=0\). The right axis is the bound \cref{eq:bound} on
    \(g^2\) for a boundary with \(\Delta\leq2\). The fill marks whether
    such a boundary exists (black: yes; grey: no; open: search not
    completed), from an exact enumeration of the boundaries of
    denominator two~\cite{SM}; marker area grows with the number of
    classes at a point. No class lies below \(N-z=12\). On that line the
    observed hypercharge, \(6Y\), is the only class with \(N=12\) and
    the only one with a boundary of \(\Delta\leq2\).}
\label{fig:landscape}
\end{figure}

\Cref{fig:landscape} shows all \(258\) locked classes with
\(|W_i|\leq2\). The enumeration was completed for \(252\); the six that
reach \(\Delta=2\), including the observed assignment, each have
\(g^2=2^{N/4}\), attaining \cref{eq:bound}. In the other six every open
sector has \(N-z\geq30\), so \(g^2\geq256\) at \(\Delta\leq2\).

Without locking the comparison changes: the unlocked assignment
\(X=e^c_1-e^c_2\), a vector-like pair, has a core with \(\Delta=1\) and
\(g^2=1\), and some assignments locked to one centre alone reach
\(\Delta=2\) with \(g^2\leq8\)~\cite{SM}. Four sizes of the charges,
\(\sum d|x|\) among them, are also minimised by \(6Y\) alone, for every
\(W\), since locking leaves a finite range to enumerate~\cite{SM}. The
monopole fixes the weights, and its term \(n_1\), largest for \(6Y\), makes the count a
statement of its own: a measure of the charges, not a dynamical reason
for them to be small.

\emph{Conclusion:} The two hypercharges that anomaly cancellation allows
for a Standard Model generation differ in how they meet the non-abelian
structure. The observed one is locked to the centres of \(SU(3)\) and
\(SU(2)\), which makes its gauge group a quotient and its minimal
monopole a non-abelian object whose core is the Callan--Rubakov
boundary, generated by four-fermion operators. With three generations
the \(\Z_6\) global form restricts the hypercharges to an infinite
family. Within it the observed hypercharge is the unique one whose
minimal monopole binds the fewest chiral modes, and the unique one that
admits such a boundary at \(g^2\leq8\), one Callan--Rubakov core per
generation. The global form is an input: assignments that are not
locked, and some locked to one centre alone, do as well or better.
Every competitor is, however, generation-dependent; with charges common
to the generations, locking alone gives \(6Y\). The monopole thus
supplies a canonical measure in which the observed charges are the
smallest.

\emph{Data Availability:} The code that produces every number quoted
here is available at \url{https://zenodo.org/records/24663602}.

\emph{AI Use:} Outside of defining, formulating, and structuring the
problem, the author has been assisted by Claude Opus 5.5 (Anthropic) in
all other aspects of the paper. All AI-generated suggestions, code, and
source citations were fully reviewed and verified by the author against
primary sources. The author accepts full responsibility for the accuracy
and integrity of the final manuscript.

\clearpage
\onecolumngrid
\setcounter{secnumdepth}{3}
\setcounter{section}{0}
\setcounter{equation}{0}
\setcounter{table}{0}
\renewcommand{\thesection}{S\arabic{section}}
\renewcommand{\theequation}{S\arabic{equation}}
\renewcommand{\thetable}{S\Roman{table}}

\begin{center}
\textbf{\large Supplemental Material}
\end{center}

This supplement gives the definitions of the generating dimension
\(\Delta\) and the boundary entropy \(\ln g\), the structure of
boundaries with \(\Delta\leq2\), the full proof of the three-generation
theorem, the bound at the non-minimal sectors, charge minimality, the
number of modes at the core, the stability of the core, and the
computations quoted in the main text.

\section{Monopoles and movers}
\label{S-sec:movers}

The fermions are left-handed Weyl fields \(Q\sim(\mathbf 3,\mathbf 2)\),
\(u^c,d^c\sim(\bar{\mathbf 3},\mathbf 1)\), \(L\sim(\mathbf 1,\mathbf
2)\) and \(e^c\sim(\mathbf 1,\mathbf 1)\), in one or three copies, with
integer charges \(x\) under a single abelian factor \(U(1)_X\),
primitive (the charges have no common divisor). The anomaly conditions
are those of \(X\,SU(3)^2\), \(X\,SU(2)^2\), \(X\)-gravity and \(X^3\).

A monopole in the Cartan torus is a flux vector \(\mathbf
m=(m_X,m_L,m_c,m_8)\) along \(X\), \(t=2T^3\) of \(SU(2)\), and
\(t_c=2T^3\) and \(t_8=2\sqrt3\,T^8\) of \(SU(3)\). A field component
with charges \((x,t,t_c,t_8)\) sees the effective charge
\begin{align}
q(\mathbf m)=m_Xx+m_Lt+m_ct_c+m_8t_8,
\label{S-eq:q}
\end{align}
which Dirac quantisation requires to be an integer for every fermion and
gauge boson of the faithful gauge group. The triplet weights are
\((t_c,t_8)=(1,1),(-1,1),(0,-2)\), and the antitriplet weights their
negatives. In the lowest partial wave a component with \(q\neq0\) gives
\(|q|\) chiral fermions on the half-line, moving in for \(q>0\) and out
for \(q<0\). Since \(\sum q=\mathbf m\cdot\mathbf v\), with \(\mathbf
v\) the gravitational anomaly vector, which vanishes, there are equally
many in- and out-movers; we call their number \(N\), so that
\(N=\tfrac12\sum|q|\) over all components.

The minimal monopoles are those of smallest positive \(m_X\) that are
stable in the sense of Brandt and Neri~\cite{BrandtNeri:1979}: every
\(W\) boson and gluon has \(|q|\leq1\), that is \(|2m_L|\leq1\) and
\(|2m_c|,|m_c\pm3m_8|\leq1\).  Every other magnetic charge in the same
topological class has a gauge boson with \(|q|\geq2\) and an unstable
mode, so each class keeps only its stable representatives, related by
the Weyl group. For a primitive assignment locked to \(\Z_6\),
integrality on the \(W\) bosons and gluons and on the fermions gives
\(m_X\in\tfrac16\Z\), and the stable sectors with \(m_X=\tfrac16\) are
\begin{align}
\mathbf m_Y=\left(\tfrac16,\tfrac12,0,\tfrac13\right)
\label{S-eq:mY}
\end{align}
and its images under the Weyl group of \(SU(3)\times SU(2)\), six in
all: \(m_L=\pm\tfrac12\) and
\((m_c,m_8)\in\{(0,\tfrac13),(\tfrac12,-\tfrac16),(-\tfrac12,-\tfrac16)\}\).
All have the same movers up to relabelling, so it suffices to work at
\(\mathbf m_Y\). For MRW, \(m_X=1\) with no
non-abelian flux is the only stable sector; adding colour flux
\((\tfrac12,\tfrac12)\) gives \(m_c+3m_8=2\). Minimal refers to the flux
and stability; no statement about masses is made. The other sectors,
which completeness also puts in the spectrum, change nothing below; this
is shown in \cref{S-sec:sectors}.

At \(\mathbf m_Y\) the effective charges of a field of charge \(x\)
follow from \cref{S-eq:q}. Write \(x=6k+r\) with the residue \(r\) fixed
by locking: \(r=1\) for \(Q\), \(2\) for \(u^c\) and \(d^c\), \(3\) for
\(L\) and \(0\) for \(e^c\). Then
\begin{align}
Q&:\ q=k+(1,1,0;\,0,0,-1), & \textstyle\sum|q|&=|x|+2\,\delta_{x,1},\notag\\
u^c,d^c&:\ q=k+(0,0,1), & \textstyle\sum|q|&=|x|/2,\notag\\
L&:\ q=k+(1;\,0), & \textstyle\sum|q|&=|x|/3,\notag\\
e^c&:\ q=k, & \textstyle\sum|q|&=|x|/6,
\label{S-eq:counts}
\end{align}
where for \(Q\) the first three entries are the upper weak component in
the three colours and the last three the lower one, and for \(L\) the
entries are the upper and lower components.

\section{Boundary conditions, \texorpdfstring{\(\Delta\)}{Delta} and \texorpdfstring{\(g\)}{g}}
\label{S-sec:costs}

Let \(Q\) and \(\bar Q\) be the \(r\times N\) matrices of the preserved
charges of the in- and out-movers; all four Cartan charges are
preserved. A boundary condition preserving them is a rational orthogonal
\(N\times N\) matrix \(\R\) with \(\bar Q\R=Q\), which maps in-states to
out-states. For local composite operators the out-state \(\R\lambda\) is
integral; a single fermion scatters into a twisted sector, whose states
are created by defect operators at the ends of topological
lines~\cite{Tong:2026,Wei:2026,Cordova:2026}. All statements here
concern boundaries of this form~\cite{BoyleSmith:2019}; conformal
boundaries outside it, such as their rotations by the generation
symmetries or some boundaries preserving non-abelian symmetries, such as
those of Ref.~\cite{Ohmori:2026}, are not classified. Such an \(\R\) exists
because the anomalies match, \(QQ^{\mathsf T}=\bar Q\bar Q^{\mathsf
T}\): the map \(\bar q_a\mapsto q_a\) is then an isometry between
subspaces of \(\mathbb Q^N\), which extends to an orthogonal \(\R\) by
Witt's theorem~\cite{Lam:2005}. Its boundary
state~\cite{BoyleSmith:2019} is built on the lattice
\begin{align}
\Lambda[\R]=\{\lambda\in\Z^N:\R\lambda\in\Z^N\},
\end{align}
the integer in-states that scatter into integer out-states, and has
Affleck--Ludwig boundary \(g\)-factor \(g\), boundary entropy \(\ln g\),
and squared \(g\)-factor \(g^2=\Vol\Lambda[\R]=[\Z^N:\Lambda[\R]]\). The
bulk vertex operators
\(V_{\lambda,\mu}=e^{i(\lambda\cdot\phi_{\text{in}}-\mu\cdot\phi_{\text{out}})}\)
of the two-dimensional theory of the movers have dimension
\((|\lambda|^2+|\mu|^2)/2\). In the boundary state \(\R\) the ones with
nonzero one-point functions, induced by the boundary condition, are
exactly \(\mu=\R\lambda\) with \(\lambda\in\Lambda[\R]\), of dimension
\(|\lambda|^2\), and \(\langle V_{\lambda,\R\lambda}\rangle\propto
r^{-|\lambda|^2}\) at distance \(r\) from the core~\cite{Cardy:1991}. A
basis \(\lambda_1,\dots,\lambda_N\) of \(\Lambda[\R]\) generates all of
these operators, and the cosines
\(\cos(\lambda_a\cdot\phi_{\text{in}}-\R\lambda_a\cdot\phi_{\text{out}})\)
form a symmetric gapping set for the boundary \(\R\)~\cite{Wang:2013}:
in the folded description the vectors
\(\ell_\lambda=(\lambda,\R\lambda)\) are mutually null,
\(\ell_\lambda^{\mathsf
T}\operatorname{diag}(\mathbb{I},-\mathbb{I})\ell_\mu=\lambda\cdot\mu-\R\lambda\cdot\R\mu=0\),
because \(\R\) is orthogonal, and they carry no preserved charge,
\(Q\lambda-\bar Q\R\lambda=0\). We define
\begin{align}
\Delta(\R)=\min_{\text{bases}}\ \max_a|\lambda_a|^2,
\end{align}
the generating dimension: the dimension of the operators needed to
generate the boundary. The dimensions here are those of bulk operators
of the two-dimensional theory; \(\Delta\) is a property of the boundary
condition, not the scaling dimension of a perturbation of it. The
relevant boundary operators are examined in \cref{S-sec:stability}.
Where a selection is claimed, cores are compared by \((\Delta,g)\)
minimised over \(\R\), with \(\Delta\) first. However, \cref{S-thm:main} below
does not use this ranking.

At \(\mathbf m_Y\) the flux leaves unbroken the Cartan generators and an
\(SU(2)\) inside colour, acting on the first two colours, or on another
pair at the colour image. The boundaries considered here are required to
preserve the Cartan generators; which of them also preserve the
\(SU(2)\) is shown in \cref{S-sec:stability}. The Weyl group permutes
the movers within a multiplet and maps boundaries to boundaries with the
same \(\Delta\) and \(g\), so both are Weyl invariant.

For one generation the preserved charges have rank \(N\) on the \(N\)
in-movers, at \(\mathbf m_Y\) (\(N=4\), charges \(6Y\), \(t\), \(t_c\),
\(t_8\)) and at the MRW monopole (\(N=3\), charges \(X\), \(t_c\),
\(t_8\)), so \(\bar Q\R=Q\) has the unique solution
\(\R=\mathbb{I}-\tfrac2NJ\). For \(N=4\),
\(\R\lambda=\lambda-\tfrac12(\sum\lambda_i)(1,1,1,1)\) is integral
exactly when \(\sum\lambda_i\) is even, so \(\Lambda[\R]=D_4\), of index
\(2\), and \(g^2=2\); it is spanned by the norm-\(2\) vectors \(e_i\pm
e_j\), so \(\Delta=2\). For \(N=3\),
\(\R\lambda=\lambda-\tfrac23(\sum\lambda_i)(1,1,1)\) is integral exactly
when \(\sum\lambda_i\equiv0\pmod3\), a lattice of index \(3\), so
\(g^2=3\); its vectors of norm at most \(2\) are the \(e_i-e_j\), which
span only the vectors with \(\sum\lambda_i=0\), so \(\Delta=3\), reached
with \((1,1,1)\).

An integer vector of norm \(n\leq3\) has \(n\) entries \(\pm1\) and the
rest zero. So \(\Delta=1\) means that \(\R\) is a signed permutation,
\(\Delta=2\) that the processes of the core are generated by single
reflections and four-fermion interactions, and \(\Delta=3\) that some
three-to-three scattering, a six-fermion interaction, is irreducible.

\section{Boundaries with \texorpdfstring{\(\Delta\leq2\)}{Delta <= 2}}
\label{S-sec:delta2}

For a set \(B\) of coordinates let \(D_B=\{\lambda\in\Z^B:\sum_{i\in
B}\lambda_i\ \text{even}\}\), of index \(2\) in \(\Z^B\).

\begin{lemma}
\label{S-lem:roottype}
A full-rank sublattice \(L\subseteq\Z^N\) spanned by vectors of norm \(1\) and \(2\) is
\begin{align}
L=\Z^S\oplus\textstyle\bigoplus_BD_B,
\label{S-eq:roottype}
\end{align}
with \(S\) and the blocks \(B\), each of size at least \(2\),
partitioning the coordinates. In particular \(2\Z^N\subseteq L\) and
\([\Z^N:L]=2^{\#\text{blocks}}\).
\end{lemma}

\begin{proof}
The norm-\(1\) vectors in \(L\) are \(\pm e_i\) for \(i\) in a set
\(S\). A norm-\(2\) vector \(\pm e_i\pm e_j\) with \(i\in S\) puts
\(e_j\) in \(L\), so the remaining norm-\(2\) generators involve only
coordinates outside \(S\). Join \(i\) and \(j\) when some \(\pm e_i\pm
e_j\) lies in \(L\), and let the blocks \(B\) be the connected
components of the coordinates outside \(S\). Changing the signs of some
coordinates maps \(D_B\) to itself (so the sign convention is
immaterial), and we may change signs so that the generators along a
spanning tree of a block become \(e_i-e_j\); they span the vectors of
\(\Z^B\) with zero coordinate sum. Since \(L\) has full rank, some
generator on \(B\) leaves this span, and it is then some \(e_i+e_j\);
together they span \(D_B\). A block of one coordinate would carry no
generator, contradicting full rank.
\end{proof}

\begin{lemma}
\label{S-lem:blocks}
Let \(\R\) be a boundary with \(\Delta(\R)\leq2\), and
\(\Lambda[\R]=\Z^S\oplus\bigoplus_BD_B\) as in \cref{S-lem:roottype}.
Then \(2\R\) is integral and every block has exactly four coordinates.
\(\R\) is block diagonal: each \(i\in S\) has \(\R e_i=-f_j\) for an
out-mover \(j\) whose charges are opposite to those of in-mover \(i\),
and each block \(B\) is mapped onto the span of four out-movers \(B'\)
by a \(4\times4\) orthogonal matrix with entries \(\pm\tfrac12\). Hence
\(g^2=2^{\#\text{blocks}}=2^{(N-|S|)/4}\).
\end{lemma}

\begin{proof}
\(2\Z^N\subseteq\Lambda[\R]\), so \(Z=2\R\) is integral. Since \(\R\) is
orthogonal, every row and column of \(Z\) has norm \(4\): it has a
single entry \(\pm2\), or four entries \(\pm1\) and zeros. Let
\(P=Z\bmod2\). Column \(i\) of \(P\) vanishes exactly when
\(Ze_i=\pm2f_j\), that is when \(e_i\in\Lambda[\R]\), so exactly for
\(i\in S\); columns \(i\) and \(j\) agree exactly when \(e_i\pm
e_j\in\Lambda[\R]\), so the blocks \(B\) are the classes of equal
nonzero columns, each of size at least \(2\). A nonzero row of \(P\) has
four entries \(1\), and with a \(1\) in column \(i\) it has a \(1\) in
every column of the block of \(i\); so its support is a union of blocks,
either one block of four or two blocks of two. If blocks of two exist,
every row contains either none or two of them, so the sum of their
columns vanishes mod \(2\), the distinct nonzero columns of \(P\) are
dependent, and
\([\Z^N:\Lambda[\R]]=2^{\operatorname{rank}P}<2^{\#\text{blocks}}\),
contradicting \cref{S-lem:roottype}. So every block has four
coordinates. A column in a block \(B\) has four odd entries, each in a
row whose support is \(B\); so exactly four rows \(B'\) have support
\(B\), and they vanish outside \(B\). This is the block-diagonal form.
For \(i\in S\), \(\R e_i=\pm f_j\), and \(\bar Q\R=Q\) gives \(\pm\bar
Qf_j=Qe_i\). Contracting with the flux, \(\mathbf m\cdot Qe_i=q_i>0\)
for an in-mover and \(\mathbf m\cdot\bar Qf_j=\bar q_j<0\) for an
out-mover, so the sign is minus.
\end{proof}

Let \(z\) be the largest number of disjoint pairs of an in-mover and an
out-mover with opposite charges. Then \(|S|\leq z\), and \(N-|S|\) is a
multiple of four at least \(N-z\), so
\begin{align}
g^2\geq2^{\lceil(N-z)/4\rceil}\quad\text{whenever }\Delta\leq2.
\label{S-eq:bound}
\end{align}
Pairs form only between an in-mover and an out-mover of opposite
charges, so a matching decomposes over the charge classes and every
maximal matching is maximum, leaving the same unpaired charges,
\(|n_{\rm in}(c)-n_{\rm out}(-c)|\) in each class \(c\). When \(|S|=z\),
the coordinates outside \(S\), and the out-movers outside its image, are
exactly these unpaired movers. A boundary with \(\Delta=1\) has \(g=1\)
and is a signed permutation, which requires \(z=N\).

\begin{lemma}
\label{S-lem:parity}
Let \(2\R\) be integral and \(P=2\R\bmod2\), with columns indexed by the
in-movers. Then \(\Delta(\R)\leq2\) if and only if no nonzero column of
\(P\) occurs only once and the number of distinct nonzero columns equals
\(\operatorname{rank}_{\mathbb F_2}P\).
\end{lemma}

\begin{proof}
\(\Lambda[\R]=\{\lambda:P\lambda\equiv0\bmod2\}\) has index
\(2^{\operatorname{rank}P}\). \(e_i\in\Lambda[\R]\) if and only if
column \(i\) vanishes, and \(e_i\pm e_j\in\Lambda[\R]\) if and only if
columns \(i\) and \(j\) agree. The span of these vectors is
\(\Z^{S}\oplus\bigoplus_CD_C\) over the classes \(C\) of equal nonzero
columns, which has full rank only if every class has at least two
members, and then has index \(2^{\#\text{classes}}\). It equals
\(\Lambda[\R]\) exactly when the two indices agree.
\end{proof}

\Cref{S-lem:roottype,S-lem:parity} reduce the question whether a core
has \(\Delta\leq2\), and its smallest \(g\) if so, to a finite
enumeration of the boundaries of denominator two, which is how the
figure of the main text was computed.

\section{The three-generation theorem}
\label{S-sec:theorem}

\begin{theorem}
\label{S-thm:main}
Let \(X=6Y+6W\) be a primitive anomaly-free three-generation assignment
locked to \(\Z_6\), with \(X\) the only abelian factor. At its minimal
\(\Z_6\) monopoles no boundary has \(\Delta=1\), and every boundary with
\(\Delta=2\) has \(g^2\geq8\). Among boundaries with \(\Delta\leq2\),
equality \(g^2=8\) is attained only for \(X=6Y\), up to relabelling (the
residues fix the sign of \(X\)), by one Callan--Rubakov block per
generation. Since \(g^2\) is then a power of two, every other assignment
has \(\Delta\geq3\) or \(g^2\geq16\) for each of its boundaries.
\end{theorem}

\begin{proof}
    We work at \(\mathbf m_Y\), as set out in \cref{S-sec:movers}. By
    \cref{S-eq:bound} and the remark after it, it suffices to show
    \(N-z\geq12\), with equality only for \(6Y\) and for assignments
    that we then exclude directly.

\emph{Pairs.} Two components have opposite charges only if their \(t\),
\(t_c\) and \(t_8\) are opposite. The negative of a triplet weight is
not a triplet weight, and \(Q\) has \(t=\pm1\) while \(u^c\) and \(d^c\)
have \(t=0\), so no quark component pairs with another. A component of
\(L\) pairs only with the other weak component of a copy of \(L\) of
opposite charge, and \(e^c\) only with a copy of \(e^c\) of opposite
charge. Copies with \(x\) and \(-x\) pair completely. Among the copies
of \(L\) with \(|x_L|=a\), if \(p\) have \(x_L=a\) and \(m\) have
\(x_L=-a\), a maximal matching leaves \(|p-m|\) copies unpaired, and
likewise for \(e^c\).

\emph{Counting.} With \(N=\tfrac12\sum|q|\) and \cref{S-eq:counts},
\begin{align}
N-z=\tfrac12\textstyle\sum_Q|x_Q|+n_1+\tfrac14\sum_{\bar{\mathbf
3}}|x_{\bar{\mathbf 3}}|+\tfrac16\sum_a|p_a-m_a|\,a+\tfrac1{12}\sum_b|p_b-m_b|\,b,
\label{S-eq:Nzexact}
\end{align}
where \(n_1\) is the number of copies of \(Q\) with \(x_Q=1\), the sum
over \(\bar{\mathbf 3}\) runs over the six copies of \(u^c\) and
\(d^c\), and \(a\) and \(b\) run over the values of \(|x_L|\) and
\(|x_e|\). By the triangle inequality the lepton terms are at least
\(\tfrac16|\sum x_L|+\tfrac1{12}|\sum x_e|\), with equality exactly when
the unpaired copies of \(L\) all have charges of one sign, and likewise
for \(e^c\).

\emph{Linear anomalies.} With \(\sigma=\sum x_Q\), the \(X\,SU(3)^2\),
\(X\,SU(2)^2\) and \(X\)-gravity conditions give \begin{align}
    \textstyle\sum x_{\bar{\mathbf 3}}=-2\sigma,\qquad\sum
    x_L=-3\sigma,\qquad\sum x_e=6\sigma, \end{align} and
    \(\sigma\equiv3\pmod6\) since each \(x_Q\equiv1\). Hence
\begin{align}
N-z\geq\tfrac12\textstyle\sum|x_Q|+n_1+\tfrac14\sum|x_{\bar{\mathbf 3}}|+|\sigma|\geq2|\sigma|+n_1.
\label{S-eq:Nz}
\end{align}
For \(|\sigma|\geq9\) this is at least \(18\). For \(\sigma=3\), the
quark terms are smallest for \(x_Q=(1,1,1)\), giving \(\tfrac32+3\), and
every other choice gives at least \(\tfrac{13}2+1\); the antitriplets
take values \(\equiv2\pmod6\) summing to \(-6\), and
\(\sum|x_{\bar{\mathbf 3}}|\) is smallest, \(18\), only for
\((2,2,2,-4,-4,-4)\), the next value being \(22\). So the middle
expression in \cref{S-eq:Nz} is \(12\) for the quarks of \(6Y\) and at
least \(13\) otherwise. For \(\sigma=-3\), the quark terms are smallest,
\(\tfrac72+2\), only for \(x_Q=(1,1,-5)\), and \(\sum|x_{\bar{\mathbf
3}}|\) with sum \(6\) is smallest, \(14\), only for \((-4,2,2,2,2,2)\),
giving again \(12\), and at least \(13\) otherwise. In all cases
\(N-z\geq12\), so no boundary has \(\Delta=1\), and for boundaries with
\(\Delta\leq2\) \cref{S-eq:bound} gives \(g^2\geq8\).

\emph{Equality.} \(N-z=12\) requires one of these two quark sectors and
the lepton bound to be tight. The cubic condition \(6\sum x_Q^3+3\sum
x_{\bar{\mathbf 3}}^3+2\sum x_L^3+\sum x_e^3=0\) then reads \(2\sum
x_L^3+\sum x_e^3=486\) for \(\sigma=3\) and \(=810\) for \(\sigma=-3\).
Pairs \(\pm v\) drop out of both sums. For \(\sigma=3\) the unpaired
doublets are negative with sum \(-9\), so \(x_L=(-3,-3,-3)\) or
\((-9,v,-v)\), contributing \(-162\) or \(-1458\); the unpaired singlets
are non-negative with sum \(18\), so \(x_e=(6,6,6)\), \((0,6,12)\),
\((0,0,18)\) or \((w,-w,18)\), contributing \(648\), \(1944\), \(5832\)
or \(5832\). The only solutions are \(6Y\) and
\begin{align}
F_v:\quad x_Q=(1,1,1),\ x_{\bar{\mathbf 3}}=(2,2,2,-4,-4,-4),\ x_L=(-9,v,-v),\ x_e=(0,6,12).
\end{align}
For \(\sigma=-3\) the same reasoning with all lepton signs reversed
gives contributions \(162\) or \(1458\) from \(L\) and \(-648\),
\(-1944\) or \(-5832\) from \(e^c\), and the only solution is
\begin{align}
G_v:\quad x_Q=(1,1,-5),\ x_{\bar{\mathbf 3}}=(-4,2,2,2,2,2),\ x_L=(9,v,-v),\ x_e=(-6,-6,-6).
\end{align}
Locking requires \(v\equiv3\pmod6\).

\emph{The families.} In \(F_v\) and \(G_v\) the doublets of charge \(\pm
v\) pair completely, so the unpaired movers do not depend on \(v\). A
boundary with \(\Delta\leq2\) and \(g^2=8\) has three blocks of four
coordinates by \cref{S-lem:blocks}, covering at least \(N-z=12\)
coordinates; so \(|S|=z\), and the blocks cover exactly the twelve
unpaired in-movers and, on the out side, the twelve unpaired out-movers.
By \cref{S-lem:blocks}, \(\R\) is block diagonal with \(4\times4\)
orthogonal pieces \(\R_B\) obeying \(\bar Q_{B'}\R_B=Q_B\). Each block
is therefore anomaly-free on its own, \(Q_BQ_B^{\mathsf T}=\bar
Q_{B'}\bar Q_{B'}^{\mathsf T}\); we use the entries for \(x^2\), \(t^2\)
and \(xt\).

For \(F_v\) the unpaired movers, as \((x,t)\), are: in,
\(6\times(1,1)\), \(3\times(2,0)\), \(1\times(6,0)\), \(2\times(12,0)\);
out, \(2\times(-9,-1)\), \(1\times(-9,1)\), \(6\times(-4,0)\),
\(3\times(1,-1)\). Two in-movers with \(x=12\) in one block give \(\sum
x^2\geq288\), more than any four out-movers reach (\(3\cdot81+16=259\)).
A block holding one has \(\sum x^2\geq144+3\) on the in side, while four
out-movers with at most one \(x=-9\) reach \(81+3\cdot16=129\). So each
of the two blocks holding an \(x=12\) in-mover needs two of the three
out-movers with \(x=-9\), which is impossible.

For \(G_v\) the unpaired movers are: in, \(4\times(1,1)\),
\(5\times(2,0)\), \(2\times(9,1)\), \(1\times(9,-1)\); out,
\(2\times(1,-1)\), \(1\times(-5,1)\), \(4\times(-5,-1)\),
\(2\times(-4,0)\), \(3\times(-6,0)\). Two in-movers with \(x=9\) in one
block give \(\sum x^2\geq162\), more than any four out-movers reach
(\(3\cdot36+25=133\)), so each block holds exactly one, and some block
holds one with \(t=1\). In that block let \(k\leq3\) count the in-movers
\((1,1)\), and \(a\leq2\), \(p\) and \(m\) the out-movers \((1,-1)\),
\((-5,1)\) and \((-5,-1)\). The \(xt\) and \(t^2\) conditions read
\begin{align}
9+k+a=5(m-p),\qquad1+k=a+p+m.
\end{align}
The first gives \(k+a=1\) and \(m-p=2\), and then the second gives
\(k=1\), \(a=p=0\), \(m=2\). The remaining two in-movers are \((2,0)\),
so the in side has \(\sum x^2=81+1+8=90\). The remaining two out-movers
are \(b\) with \(x=-4\) and \(e\) with \(x=-6\), \(b+e=2\), and the
\(x^2\) condition \(50+16b+36e=90\) has no solution.

So neither family has a core with \(\Delta\leq2\) and \(g^2=8\), for any \(v\).

\emph{The observed hypercharge.} For \(6Y\), \(N=12\) and \(z=0\), and
the Callan--Rubakov boundary of each generation,
\(\R=\mathbb{I}-\tfrac12J\) on its four in- and four out-movers, has
\(\Lambda=D_4\). Together they give \(\Delta=2\) and \(g^2=8\).
\end{proof}

\section{Non-minimal sectors}
\label{S-sec:sectors}

Completeness puts every allowed flux in the spectrum. For every locked
class \(X=6Y+6W\), every sector with \(m_X=k/6\), \(k\geq1\), other than
the minimal ones, has \(N-z\geq13\), so \cref{S-eq:bound} gives
\(g^2\geq16\) for any boundary with \(\Delta\leq2\) there. Sectors with
\(m_X<0\) are those of the antimonopole, with in- and out-movers
exchanged and the same \(N-z\). The charge-three monopole of the
Standard Model treated in Ref.~\cite{Ohmori:2026} is among these
sectors: from its movers it has \(m_X=\tfrac12\), \(m_L=\tfrac12\) and
no colour flux, in the class \(k=3\), and is Brandt--Neri stable. One
generation has \(9\) in-movers (\(Q\), \(d^c\), and \(e^c\) with
\(q=3\)) and \(9\) out-movers (\(u^c\) with \(q=-2\), and \(L\) with
\(q=-1\) and \(-2\)). The \(480\) boundaries found preserve \(SU(3)\),
the rotations and an extra \(U(1)\) (Sec.~6.2.3 and eq.~(6.22) of
Ref.~\cite{Ohmori:2026}), and rest on the conformal subalgebra
\(\widehat{u}(1)_{30}\oplus\mathrm{Vir}_{4/5}\) (its Sec.~6.2.1),
not on a rational orthogonal gluing of the movers, so they lie outside
the class considered here; for boundaries of the form considered here,
three generations at \(k=3\) have \(N-z\geq\tfrac{27}2\).

\emph{Zero abelian flux.} The fundamental group of the faithful group is
\(\Z\), and the class of a sector is \(6m_X\): sectors with \(m_X=0\)
are topologically trivial and carry no conserved magnetic charge, so
completeness does not require them. Among the \(1305\) allowed fluxes
with \(m_X=0\) and every non-abelian flux at most \(4\) in size, only
the vacuum is Brandt--Neri stable; the others decay. They must be
excluded from the comparison, not merely bounded. With \(m_X=0\) the
number of movers depends only on the non-abelian flux, so it is the same
for every class, while their \(X\) charges differ. At the coroot
\(m_L=1\), with \(N=12\), the block \(\R=\mathbb{I}-\tfrac12J\) on the
three colours of \(Q\) and one component of \(L\) needs \(3x_Q+x_L=0\)
on each block, and \(111\) of the \(258\) classes with \(|W_i|\leq2\),
\(6Y\) among them, reach \(\Delta=2\) and \(g^2=8\) there.

\emph{Quark movers never pair.} A pair needs opposite \(x\). The
residues of \(x\) modulo \(6\) are \(1\) on \(Q\), \(2\) on \(u^c\) and
\(d^c\), \(3\) on \(L\) and \(0\) on \(e^c\), and minus the quark
residues, \(5\) and \(4\), are none of these. So \(N-z\) is at least the
number of quark in-movers. Since the non-abelian weights of a multiplet
sum to zero, the sum of \(q\) over the quark components is \(\tfrac
k6\sum_{\text{gen}}(6x_Q+3x_u+3x_d)\), which vanishes by the
\(X\,SU(3)^2\) condition. So quark in- and out-movers are equally many,
and
\begin{align}
N-z\geq\tfrac12\textstyle\sum_{\text{quark components}}|q|.
\label{S-eq:quarkbound}
\end{align}

\emph{Large abelian flux.} Within a multiplet of dimension \(d\),
\(\sum|q|\geq|\sum q|=dk|x|/6\), with \(|x|\geq1\) on \(Q\) and
\(|x|\geq2\) on the antitriplets. Each generation gives at least
\(6+6+6\), so the right side of \cref{S-eq:quarkbound} is at least
\(\tfrac12\cdot\tfrac k6\cdot54=\tfrac92k\), which is at least
\(\tfrac{27}2\) for \(k\geq3\).

\emph{Abelian flux \(\tfrac16\) and \(\tfrac13\).} The right side of
\cref{S-eq:quarkbound} is a sum over generations and species of
\(\sum_c|kx/6+b_c|\), with \(b_c\) the non-abelian part of
\cref{S-eq:q}. For any \(x\) it is at least
\(\sum_c|b_c-\operatorname{med}b|\). Pairing components, this is at
least \(6|m_L|\) for \(Q\), from its three weak doublets, at least
\(2R\) for \(Q\) and at least \(R\) for each antitriplet, where \(R\) is
the spread of the colour eigenvalues \(m_c+m_8\), \(-m_c+m_8\),
\(-2m_8\), and \(R\geq\max(|m_c|,2|m_8|)\). Hence
\begin{align}
N-z\geq\tfrac32\left[\max(6|m_L|,2R)+2R\right],
\end{align}
which is at least \(13\) unless \(|m_L|\leq1\), \(|m_c|\leq2\) and
\(|m_8|\leq1\). In that range there are \(30\) non-minimal allowed
fluxes with \(k=1\) and \(54\) with \(k=2\). Minimising each
generation's quark charges separately over their residue classes gives
\(N-z\geq\tfrac{27}2\) at all of them for \(k=1\). For \(k=2\) it does
so except at three fluxes, the Weyl images of
\((\tfrac13,0,0,-\tfrac13)\), where it gives \(9\); there the
\(X\,SU(3)^2\) condition raises the quark bound to \(12\), and the
leptons add more. With \(m_L=0\) a lepton component has \(q=kx/6\) and
pairs only with a lepton of its own species and opposite charge, so the
unpaired movers of each species carry its net number of movers,
\(S_L=\tfrac k3\sum x_L\) and \(S_e=\tfrac k6\sum x_e\). The
\(X\,SU(2)^2\) condition gives \(\sum x_L=-3\sigma\), and the
gravitational and \(X\,SU(3)^2\) conditions give \(2\sum x_L+\sum
x_e=0\), so \(S_L=-k\sigma=-S_e\). At least \(k|\sigma|\geq3k=6\) lepton
in-movers are unpaired, and \(N-z\geq18\) there.

The bound is attained at \(k=2\). For the locked classes with
\(|W_i|\leq2\), and each non-abelian flux at most \(2\) in size, a
direct computation gives smallest \(N-z\) equal to \(18\) over the
unstable sectors with \(m_X=\tfrac16\), \(18\) at \(m_X=\tfrac13\) and
\(27\) at \(m_X=\tfrac12\).

\section{Charge minimality}
\label{S-sec:minimal}

Locking fixes \(x\) modulo \(6\) on every field, up to the sign of
\(X\), so each charge has a smallest possible size \(m_s\): \(1\) on
\(Q\), \(2\) on \(u^c\) and \(d^c\), \(3\) on \(L\) and \(0\) on
\(e^c\). Let a size of the charges be \(\|x\|=\sum_iw_s\phi(|x_i|)\),
with weights \(w_s\) and \(\phi\) increasing, or \(\|x\|=\max_i|x_i|\).
A class with \(\|x\|\leq\|6Y\|\) has every charge bounded, by
\(w_s\phi(|x_i|)\leq\|6Y\|-F+w_s\phi(m_s)\) with
\(F=3\sum_sw_s\phi(m_s)\), or by \(|x_i|\leq6\) for the maximum.
Enumerating the anomaly-free classes in that range, joining three
generations through their anomaly terms, gives \cref{S-tab:minimal}: in
each case \(6Y\) is the unique minimum, for every \(W\).

\begin{table}[ht]
\begin{tabular}{lccc}
\toprule
size & value at \(6Y\) & range \(|x|\leq\) for \((Q,u^c,d^c,L,e^c)\) &
classes with size \(\leq\) that of \(6Y\) \\
\midrule
\(\sum|x|\) & \(48\) & \((25,26,26,27,24)\) & \(6Y\) only \\
\(\sum d|x|\) & \(108\) & \((7,14,14,21,36)\) & \(6Y\) only \\
\(\sum dx^2\) & \(360\) & \((6,8,8,10,14)\) & \(6Y\) only \\
\(\max|x|\) & \(6\) & \((6,6,6,6,6)\) & \(6Y\) only \\
\bottomrule
\end{tabular}
\caption{Sizes of the charges over the \(\Z_6\)-locked three-generation
classes, with \(d\) the dimension of the multiplet.}
\label{S-tab:minimal}
\end{table}

\Cref{S-thm:main} does not use this. The monopole fixes two sizes of the
charges. The number of modes, \(N=\tfrac1{12}\sum d|x|+n_1\), is the
second row of \cref{S-tab:minimal} with \(n_1\) added; since \(n_1\) is
largest for \(6Y\), its unique minimum at \(6Y\), shown in the next
section, does not follow from the table.

For boundaries with \(\Delta\leq2\) the size is \cref{S-eq:Nzexact},
whose minimum is shared by \(6Y\), \(F_v\) and \(G_v\); only the block
structure of the boundary separates them.

\section{Fewest modes}
\label{S-sec:modes}

The number \(N\) of in-movers, equal to the number of out-movers, is the
central charge of the two-dimensional theory at the core. By
\cref{S-eq:counts}, \(N=\tfrac12\sum|q|=\tfrac1{12}\sum d|x|+n_1\), with
\(d\) the dimension of the multiplet: the count is a weighted size of
the charges. For every locked class, at its minimal monopoles, \(N\geq
N-z\geq12\) by \cref{S-eq:Nzexact}, and \(N-z=12\) only for \(6Y\),
\(F_v\) and \(G_v\). In \(F_v\) and \(G_v\) the lepton doublets of
charge \(v\) and \(-v\), with \(v\equiv3\bmod6\), give \(|v|/3\)
in-movers and as many out-movers of opposite charges, so
\(z\geq|v|/3\geq1\) and \(N\geq13\). So \(6Y\) is the unique locked
class whose minimal monopole binds the fewest modes, \(N=12\), for every
\(W\). No ranking enters, and no boundary condition: only the lowest
partial wave of premise~(iii) is used. At the non-minimal sectors
\(N\geq N-z\geq13\). For the classes with \(|W_i|\leq2\) the smallest
values of \(N\) are \(12\) for \(6Y\) alone, then \(13\), \(13\),
\(14\); the class \(F_3\) tied with \(6Y\) on \(g\) has \(N=13\) and
\(z=1\). Within the locked family the count and the \(\Delta\)-first
ranking select \(6Y\), each without the other. The smallest \(g^2\) over
all boundaries is known only for \(6Y\) and \(F_3\), both \(6\), so no
claim is made for a ranking by \(g\) first. Within \(\Delta\leq2\) the
boundary measures reduce to a count, \(g^2=2^{\#\text{blocks}}\) with at
least \((N-z)/4\) blocks, and the boundary adds the block condition that
excludes \(F_v\) and \(G_v\). A pair counted by \(z\) joins an in-mover
and an out-mover of opposite charges, which arise only from two copies
of \(L\) or of \(e^c\) with opposite \(x\); such copies admit the
gauge-invariant mass term \(L_iL_j\) or \(e^c_ie^c_j\), and no quark
bilinear is a colour singlet. So \(z=0\) for any assignment without a
gauge-invariant mass term. Then \cref{S-eq:bound} reads
\(g^2\geq2^{\lceil N/4\rceil}\), and \(N\geq12\), with equality only for
\(6Y\), gives \cref{S-thm:main} without the analysis of \(F_v\) and
\(G_v\), which have \(z\geq1\). Of the \(258\) classes with
\(|W_i|\leq2\), all \(133\) with \(z>0\) have such a mass term; among
the \(76\) with none, the smallest values of \(N\) are \(12\) for \(6Y\)
alone, then \(14\), \(14\), \(15\).

Counting does not extend to the comparison between global forms. For one
generation the minimal monopole of the observed hypercharge binds \(4\)
modes in the faithful form \(\Z_6\), and that of MRW, whose only
consistent form is the product group, binds \(3\). Counting would favour
MRW, while both boundary measures favour the observed hypercharge,
\(\Delta=2\) and \(g^2=2\) against \(\Delta=3\) and \(g^2=3\).

\section{Stability of the core}
\label{S-sec:stability}

The \(g\)-theorem~\cite{Affleck:1991,Friedan:2004} states that \(g\)
decreases along a boundary renormalisation-group flow in a fixed bulk
theory. It does not compare theories. At the minimal monopoles of \(6Y\)
the smallest \(g^2\) over all boundaries is \(6\) (\cref{S-tab:gfirst}),
below the \(g^2=8\) of the \(\Delta=2\) core, so we ask whether a
symmetric boundary flow connects them.

\emph{Uniqueness and generations.} Enumerating the boundaries of
denominator two up to permutations of identical in-movers, \(6Y\) has
exactly one boundary with \(\Delta\leq2\) and \(g^2=8\) in each minimal
sector: three blocks of four in- and four out-movers, each carrying the
charges of one generation, each with \(g^2=2\). One generation at the
same flux has \(4\) in- and \(4\) out-movers, and the smallest \(g^2\)
over all its boundaries is \(2\). A boundary that is block diagonal over
the generations therefore has \(g^2\geq8\), and every boundary with
\(g^2<8\) mixes them. Each of the four boundaries with \(g^2=6\), up to
permutations of identical in-movers, joins all twelve in-movers and all
twelve out-movers in a single block.

\emph{Boundary operators.} Poisson resummation of the boundary state
over \(\Lambda[\R]\) gives the boundary primaries: the vertex operators
\(e^{i\mu\cdot\phi_{\text{in}}}\) with \(\mu\in\Lambda[\R]^*\), of
dimension \(h=|\mu|^2/2\), and the currents at \(h=1\). The operator
\(\mu\) carries charges \(Q\mu\). For a boundary of denominator two,
\(\Lambda[\R]=\{\lambda:P\lambda\equiv0\bmod2\}\) with \(P=2\R\bmod2\),
so \(\Lambda[\R]^*=\Z^N+\tfrac12\operatorname{row}_{\mathbb F_2}(P)\).
For the \(\Delta=2\) core of \(6Y\), \(\Lambda[\R]=D_4^3\). Its \(72\)
vertex operators with \(h<1\) all have \(h=\tfrac12\): the single movers
\(\pm e_i\) and the vectors \(\tfrac12(\pm1,\pm1,\pm1,\pm1)\) on each
block. None is neutral under the preserved charges, so the core has no
relevant symmetric boundary operator, and no symmetric boundary flow
leaves it.

\emph{Marginal operators.} Of the \(1800\) vertex operators with
\(h=1\), \(72\) are neutral. They form three families of \(24\): \(\mu\)
integral, bilinears of in-movers; \(\R\mu\) integral, bilinears of
out-movers; and neither, fields that exist only on the boundary. Each
family is the root system of \(SU(3)^4\), the generation \(SU(3)\) of
each of the four mover species: \(4\times6=24\) roots, the \(8\) Cartan
generators being among the currents \(\partial\phi\). Within a family
the inner products are integers; between families some are
\(\pm\tfrac12\), so fields of different families are not mutually local.
Together with them, the neutral Cartan currents \(\partial\phi\), of
which there are \(N-\operatorname{rank}Q=8\), are the neutral marginal
operators.

\emph{Every marginal direction is tangent to a conformal family.} An
in-mover bilinear \(\mu\) has \(\R\mu\) non-integral, so the core does
not map it to an out-mover current, and likewise for the out-mover
bilinears: the core breaks the continuous generation symmetries of the
in- and out-movers, which are symmetries of the free movers only while
Yukawa couplings vanish, keeping their Cartan subgroups and the
permutations of the generations. Let \(G\) be the group of these bulk
symmetries. It acts on boundary conditions without changing \(g\), and
deforming a boundary by a bulk current is that action,
infinitesimally~\cite{Callan:1994}. The boundary-only family has an
integral Gram matrix with diagonal \(2\), so its fields are mutually
local and span an even lattice; with the Cartan currents along their
span they form a current algebra on the boundary, and deforming by it is
exactly marginal~\cite{Recknagel:1998}. Let \(M\) be the resulting
family of conformal boundaries, along which \(g\) is constant. The map
\(G\times M\to\{\text{boundaries}\}\), \((U,m)\mapsto U\cdot m\), has at
the core a differential whose image contains the in- and out-mover
bilinears, the boundary-only family and the Cartan currents, that is
every neutral marginal operator. So every neutral marginal direction,
including mixtures of families that are not mutually local, is tangent
to a curve of conformal boundaries in \(G\cdot M\) along which \(g\) is
constant. Turning this into an all-orders statement that no combination
is marginally relevant would require conformal perturbation theory for
mutually non-local boundary fields, which we do not attempt. With no
relevant symmetric operator, the core is locally stable: no relevant
symmetric flow leaves it. This answers the objection from the
\(g\)-theorem but does not discriminate between boundaries. For a
general rational \(\R\), \(\Lambda[\R]=\Z^N\cap\R^{\mathsf T}\Z^N\), so
\(\Lambda[\R]^*=\Z^N+\R^{\mathsf T}\Z^N\), with
\([\Lambda^*:\Z^N]=g^2\). The four boundaries of \(6Y\) with \(g^2=6\),
up to permutations of identical in-movers, have relevant vertex
operators at \(h=\tfrac16,\tfrac12,\tfrac23,\tfrac56\), and the boundary
of \(F_3\) with \(g^2=6\) likewise, in both minimal sectors; none of
them is neutral. Every boundary in contention is therefore stable
against relevant symmetric deformations.

\emph{Unbroken colour symmetry.} The \(SU(2)\) inside colour acts on the
movers through its currents: for an unbroken root \(\alpha\), the sum of
\(e^{i(e_a-e_b)\cdot\phi_{\text{in}}}\) over the pairs of in-movers that
are components of one field with charges differing by \(\alpha\), and
likewise on the out-movers. A boundary preserves the \(SU(2)\) when
\(\R\) maps every in-mover term to an out-mover term,
\(\R(e_a-e_b)=f_c-f_d\), bijectively. With no Yukawa couplings,
identical copies in different generations may be relabelled. Up to such
relabelling, the \(\Delta=2\) core of \(6Y\) preserves the \(SU(2)\) in
both minimal sectors: in each block the doublet of upper-\(Q\) colours
is glued to the two colours of \(u^c\). All movers of \(6Y\) have
\(|q|=1\), so in the lowest partial wave they are rotation singlets, and
rotations act trivially on the core. Requiring either symmetry elsewhere
can only remove boundaries, so no exclusion is affected. Of the four
boundaries of \(6Y\) with \(g^2=6\), two preserve the \(SU(2)\) and two
break it under every relabelling; the boundary of \(F_3\) with \(g^2=6\)
preserves it, so the tie of \cref{S-sec:ranking} survives the symmetry.

\section{The order of the ranking}
\label{S-sec:ranking}

Ranking \(g\) first, the observed hypercharge ties with \(F_3\), the
class \(6Y+6(L_3+e^c_3-L_1-e^c_1)\), with \(x_L=(-9,-3,3)\) and
\(x_e=(0,6,12)\); the other choices of the two lepton generations, and
of the pairing of \(L\) with \(e^c\), are relabellings of it and give
the same class: both have smallest \(g^2=6\) over all boundaries at
their minimal monopoles, a value proved minimal by an exhaustive search
over denominators up to five, since a boundary with \(g^2=n\leq5\) has
\(n\Z^N\subseteq\Lambda[\R]\), so its denominator divides \(n\). \(F_3\)
has no boundary with \(\Delta\leq2\) at all. By \cref{S-lem:blocks} each
row of \(\R\) is \(\pm\) a unit vector or has four entries
\(\pm\tfrac12\), and \(\bar Q=Q\R^{\mathsf T}\), so the charges of each
out-mover are minus those of one in-mover or half a signed sum of those
of four in-movers. The out-movers from the doublet with \(x_L=-9\) have
\((x,t,t_c,t_8)=(-9,\pm1,0,0)\). No in-mover has \(x=9\); the in-movers
have \(x\in\{1,2,3,6,12\}\), and running over the signed sums of four of
them, with all four charges, none equals \((-18,\pm2,0,0)\); the sums
with \(x=-18\) and \(t=\pm2\), such as \(-(12+3+2+1)\), have nonzero
colour charge. A boundary with \(g^2=6\) has
\(6\Z^N\subseteq\Lambda[\R]\), so \(6\R\) is integral, and since \(6\)
is not a power of \(2\), \(\Delta\geq3\) by \cref{S-lem:blocks}.
Enumerating exhaustively the boundaries of denominator \(6\) and volume
\(6\), and computing \(\Delta\) for each, gives \cref{S-tab:gfirst}. The
two classes tie again, at \((g^2,\Delta)=(6,6)\); only ranking
\(\Delta\) first separates them.

\begin{table}[ht]
\begin{tabular}{lcc}
\toprule
class & boundaries with \(g^2=6\), per sector & smallest \(\Delta\) among them \\
\midrule
\(6Y\) & \(4\) & \(6\) \\
\(F_3\) & \(1\) & \(6\) \\
\bottomrule
\end{tabular}
\caption{Boundaries with \(g^2=6\) at the two minimal monopoles, up to
relabelling identical movers.}
\label{S-tab:gfirst}
\end{table}

\section{Locking to one centre}
\label{S-sec:partial}

Without locking, the anomaly-free assignment \(X=e^c_1-e^c_2\), with
\(x_e=(1,-1,0)\) and every other field neutral, has a stable minimal
monopole of \(X\) flux one binding one in-mover and one out-mover of
opposite charges; the trivial reflection glues them, with \(\Delta=1\)
and \(g^2=1\). They form a vector-like pair, with the gauge-invariant
mass \(e^c_1e^c_2\). A primitive assignment is locked to the centre of
\(SU(2)\) alone (\(\Z_2\)) when \(X\) is odd on \(Q\) and \(L\) and even
on \(u^c\), \(d^c\) and \(e^c\), and to the centre of \(SU(3)\) alone
(\(\Z_3\)) when, up to sign, \(X\equiv1\) on \(Q\), \(2\) on \(u^c\) and
\(d^c\), and \(0\) on \(L\) and \(e^c\), modulo \(3\). The faithful
group is then \(SU(3)\times SU(2)\times U(1)/\Gamma\), and its minimal
monopoles carry \(m_X=\tfrac12\) or \(\tfrac13\). \Cref{S-tab:partial}
lists the smallest \(g^2\) among boundaries with \(\Delta\leq2\) among
the three-generation assignments locked to exactly one centre, with
every charge \(|x|\) at most the stated height. Neither centre alone
singles out the observed hypercharge.

\begin{table}[ht]
\begin{tabular}{lcccp{0.42\textwidth}}
\toprule
\(\Gamma\) & height & classes & smallest \(g^2\) at \(\Delta\leq2\) & example \\
\midrule
\(\Z_3\) & \(6\) & \(103\) & \(4\) (\(\Delta=2\)) & \(x_Q=(-2,1,1)\), \(x_{u^c}=x_{d^c}=(-1,-1,2)\), leptons neutral \\
\(\Z_2\) & \(7\) & \(1722\) & \(8\) (\(\Delta=2\)) & \(x_Q=(-1,1,1)\), \(x_{u^c}=(-2,0,0)\), \(x_{d^c}=(-2,0,2)\), \(x_L=-1\), \(x_e=2\) \\
\bottomrule
\end{tabular}
\caption{Assignments locked to the centre of only one factor.
Generations in the order listed; for \(\Z_2\), \(x_L\) and \(x_e\) are
the same in every generation. Among the classes up to height \(7\), the
\(\Z_2\) example is the only one that reaches \(g^2\leq8\) with
\(\Delta\leq2\). }
\label{S-tab:partial}
\end{table}

\section{One generation under other global forms}
\label{S-sec:quotients}

\Cref{S-tab:quot} gives the data behind Table~I of the main text and the
MRW sector with colour flux. For each global form \(SU(3)\times
SU(2)\times U(1)/\Gamma\) only the flux sectors whose centre classes lie
in \(\Gamma\) are admitted, and the minimal stable ones are computed for
the observed hypercharge; only \(\Z_6\) is the faithful form, and the
other rows are counterfactual. MRW is locked to neither centre, so its
only consistent form is the product group. A lattice of index \(n\)
contains \(n\Z^N\), so a boundary with \(g^2\leq3\) has denominator at
most \(3\); an exhaustive search over denominators up to \(3\) that
finds none proves \(g^2\geq4\).

\begin{table}[ht]
\begin{tabular}{llcccc}
\toprule
assignment & \(\Gamma\) & sector \((m,m_L,m_c,m_8)\) & movers & \(g^2\) & \(\Delta\) \\
\midrule
\(6Y\) & \(\Z_6\) & \((\tfrac16,\tfrac12,0,\tfrac13)\), \((\tfrac16,\tfrac12,\tfrac12,-\tfrac16)\) & \(4\) & \(2\) & \(2\) \\
\(6Y\) & \(\Z_3\) & \((\tfrac13,0,0,-\tfrac13)\), \((\tfrac13,0,\tfrac12,\tfrac16)\) & \(6\) & \(3\) & \(3\) \\
\(6Y\) & \(\Z_2\) & \((\tfrac12,\tfrac12,0,0)\) & \(9\) & \(6\) & \(3\) \\
\(6Y\) & \(1\) & \((1,0,0,0)\) & \(18\) & \(\geq4\) & \\
MRW & \(1\) & \((1,0,0,0)\) & \(3\) & \(3\) & \(3\) \\
\midrule
\(6Y\) & \(\Z_2\) & \((\tfrac12,\tfrac12,\tfrac12,\tfrac12)\), unstable & \(10\) & \(\geq4\) & \\
\(6Y\) & \(1\) & \((1,0,\tfrac12,\tfrac12)\), unstable & \(18\) & \(\geq4\) & \\
MRW & \(1\) & \((1,0,\tfrac12,\tfrac12)\), unstable & \(5\) & \(4\) & \(3\) \\
\bottomrule
\end{tabular}
\caption{Minimal sectors for one generation, with \(m\) the flux along
\(6Y\) or \(X_{\text{MRW}}\). Above the line, the stable sectors; below,
sectors of the same \(m\) with a gauge boson of \(|q|=2\), which are not
minimal. Entries without a bound sign are exact.}
\label{S-tab:quot}
\end{table}

\section{Computations}
\label{S-sec:code}

Every number quoted is produced by the code at
\url{https://zenodo.org/records/24663602}. All
arithmetic is exact, in integers and rationals. None of the checks below
is used in the proof of \cref{S-thm:main}, which is analytic for every
\(W\) and every \(v\); they test it independently. The cores of the
locked classes with \(|W_i|\leq2\) are computed by enumerating the
boundaries of denominator two up to the symmetries of identical movers
and applying \cref{S-lem:parity}. A separate script checks
\cref{S-eq:Nz} on all these classes, that the classes with \(N-z=12\)
are exactly \(6Y\) and the members of \(F_v\) and \(G_v\) in range, that
\(F_v\) and \(G_v\) admit no splitting of their unpaired movers into
three anomaly-free blocks for \(v\leq51\), and, by exact enumeration,
that \(F_3\) and \(G_3\) have no boundary with \(\Delta\leq2\) at all.

The figure of the main text covers the \(258\) locked classes with
\(|W_i|\leq2\). For \(252\) of them the enumeration was completed at
\(\mathbf m_Y\) and, as a check, at its colour image; in \(246\),
including \(35\) with \(N\geq33\), it finds no boundary with
\(\Delta\leq2\), often at once because some out-mover has no admissible
row of denominator two. For the remaining six classes, all with 
\(N\geq33\), it was not completed. For them the code computes \(N\)
and \(z\) directly, with no enumeration of boundaries: every sector left
open has \(N-z\geq30\), so \cref{S-eq:bound} gives
\(g^2\geq2^{\lceil30/4\rceil}=256\) for any boundary with
\(\Delta\leq2\).

The bound at the non-minimal sectors and \cref{S-tab:minimal} rest on
finite enumerations, of the fluxes in the stated range and of the quark
charges in their residue classes, and of the classes within the stated
ranges of charges; each has its own script. A separate script computes
\(N-z\) at all sectors with \(m_X=\tfrac16\) (unstable), \(\tfrac13\)
and \(\tfrac12\) with \(\max(|m_L|,|m_c|,|m_8|)\leq2\), for every locked
class with \(|W_i|\leq2\); another checks the sectors with \(m_X=0\).

The boundary operators of the \(\Delta=2\) core, their charges, the
families of neutral marginal operators with their root systems, Gram
matrices and the count of tangent directions, and the block structure of
the boundaries with \(g^2=8\) and \(g^2=6\), are computed exactly from
the boundaries found by the enumerations. Another script computes \(N\)
and \(z\) at the minimal monopoles of the \(258\) classes, and the sizes
and lepton charges of \(6Y\) and \(F_3\), and checks the identity for
\(N\) at every minimal sector and that every class with \(z>0\) has a
gauge-invariant mass term. \Cref{S-tab:gfirst} comes from the
enumeration of boundaries of denominator six described in
\cref{S-sec:ranking}, \cref{S-tab:partial} from a scan of the
assignments locked to one centre, \cref{S-tab:quot} from exact searches
over all boundaries of the one-generation sectors, and the stability of
every sector used from a separate script. The check of the \(F_3\)
out-movers in \cref{S-sec:ranking} is part of the script that checks the
theorem, and the unlocked example of \cref{S-sec:partial} has a script
of its own. A further script checks which of these boundaries preserve
the unbroken \(SU(2)\) inside colour, over all relabellings of identical
movers.

\end{document}